\documentclass[10pt, journal, letterpaper, twocolumn]{IEEEtran}

\usepackage{cite}
\usepackage{amsmath,amssymb,amsfonts,amsthm}
\usepackage{graphicx}
\usepackage[caption=false,font=footnotesize]{subfig}
\usepackage{epstopdf}
\usepackage{booktabs}
\usepackage{color}
\usepackage{multirow}
\usepackage{array}
\usepackage{float}
\usepackage{threeparttable}
\usepackage[table]{xcolor}
\usepackage[hidelinks]{hyperref}

\DeclareGraphicsExtensions{.eps,.pdf,.png,.jpg,.jpeg}
\newtheorem{theorem}{Theorem}

\newtheorem{remark}{Remark}

\allowdisplaybreaks[2]
\makeatletter
\newcommand{\TGCNmarginfont}{\normalfont\fontsize{9}{11}\selectfont}
\def\ps@tgcnpostprint{%
  \def\@oddhead{\TGCNmarginfont Submitted to IEEE Transactions on Green Communications and Networking (TGCN)\hfil}%
  \let\@evenhead\@oddhead
  \def\@oddfoot{\TGCNmarginfont THIS IS AN AUTHOR-CREATED PREPRINT VERSION\hfil}%
  \let\@evenfoot\@oddfoot
}
\makeatother

\begin{document}

	\title{Radiation-Aware Green Satellite Edge Computing via Perturbed Lyapunov Control and Analytical Checkpointing}

	\author{Keyvan Aghababaiyan, \emph{Member, IEEE}%
		\thanks{The work of K. Aghababaiyan is supported in part by the European Union under the 2024 MSCA Postdoctoral Fellowship program (project no. 101207598).}
		\thanks{Keyvan Aghababaiyan is with the Universidad Miguel Hern\'{a}ndez de Elche, 03202 Elche, Spain (e-mail: kaghababaiyan@umh.es).}}

	\maketitle
	\pagestyle{tgcnpostprint}
	\thispagestyle{tgcnpostprint}

	\begin{abstract}
		Low-Earth-orbit (LEO) satellites use commercial off-the-shelf (COTS) processors for onboard remote sensing and Internet of Things (IoT) tasks. Standard power controllers lower voltage and clock frequency through dynamic voltage and frequency scaling (DVFS) to save energy. Inside trapped-proton belts such as the South Atlantic Anomaly (SAA) and polar horns, lower supply voltage reduces noise margins and causes an exponential rise in transient single-event upsets (SEUs), so repeated restarts increase both delay and total energy. We address this conflict with a radiation-aware Lyapunov controller (RA-GLyapunov) that joins orbital radiation maps, voltage-dependent SEU rates, and renewal checkpointing with Ka-band inter-satellite link (ISL) offloading under eclipse battery limits and a soft-error reliability bound. A perturbed quadratic Lyapunov function avoids idle stalling and splits each slot into onboard compute and peer dispatch subproblems. We derive exact principal Lambert-$W$ optima for checkpoint interval and weighted ISL power, and prove $O(1/\sqrt{T})$ mean-rate stability, zero SLA violation, and a $V$-independent $[O(1/V), O(V)]$ bound. Five-seed and five-orbit tests on a 16-satellite plane show that RA-GLyapunov lowers total and wasted energy, avoids battery outages, and meets reliability and deadline targets where baselines fail.
	\end{abstract}

	\begin{IEEEkeywords}
		Satellite edge computing, energy-efficient networking, South Atlantic Anomaly, single-event upset, dynamic voltage and frequency scaling, checkpointing, perturbed Lyapunov optimization, inter-satellite offloading.
	\end{IEEEkeywords}

	\section{Introduction}
	Low-Earth-orbit (LEO) constellations have shifted from bent-pipe relaying to onboard processing, termed satellite edge computing (SEC) or orbital edge computing \cite{denby2020orbital}. Running Earth-observation and Internet of Things (IoT) tasks in orbit trims downlink congestion and avoids ground backhaul latency \cite{tang2021computation, zhang2024partial}. Because radiation-hardened avionics chips trail commercial silicon in compute density and cost, modern small satellites adopt commercial off-the-shelf (COTS) multi-core systems-on-chip (SoCs) \cite{denby2020orbital, frias2025radiation}. Operating COTS silicon in LEO imposes two coupled limits: each spacecraft harvests solar power on sunlit arcs and drains a compact battery across Earth eclipses covering about one-third of every 95-minute orbit \cite{li2024battery}, while Earth's weakened magnetic shield over the South Atlantic Anomaly (SAA) and polar horns exposes payloads to trapped-proton fluxes hundreds of times above the quiet cosmic-ray floor \cite{shah2024global}, inducing transient single-event upsets (SEUs) without permanent damage \cite{frias2025radiation}.

	Standard energy-saving controllers use dynamic voltage and frequency scaling (DVFS) to cut dynamic CMOS power in proportion to frequency cubed \cite{mao2016dynamic}. On terrestrial servers, slower clocks cut energy per bit down to static leakage. Inside high-radiation orbital zones, however, reduced supply voltage shrinks critical charge and triggers an exponential rise in soft errors \cite{zhu2009reliability}. Aggressive low-clock scaling inside the SAA then drives repeated task crashes and restarts, inflating service times, swelling queues, and burning more net energy than faster execution, a conflict termed the \emph{green backfire paradox}. Table~\ref{tab:acronyms} lists the core acronyms used in this paper.

	\begin{table}[!t]
		\centering
		\caption{Summary of Key Acronyms}
		\label{tab:acronyms}
		\resizebox{\columnwidth}{!}{%
			\begin{tabular}{@{}llll@{}}
				\toprule
				\textbf{Acronym} & \textbf{Full Term} & \textbf{Acronym} & \textbf{Full Term} \\
				\midrule
				COTS & Commercial Off-the-Shelf & LEO & Low-Earth Orbit \\
				DPP & Drift-Plus-Penalty & PA & Power Amplifier \\
				DSR & Deadline Satisfaction Ratio & SAA & South Atlantic Anomaly \\
				DVFS & Dyn. Voltage \& Freq. Scaling & SEC & Satellite Edge Computing \\
				FIFO & First-In, First-Out & SEU & Single-Event Upset \\
				ISL & Inter-Satellite Link & SLA / SoC & Service-Level Agr. / State of Charge \\
				\bottomrule
		\end{tabular}}
	\end{table}

	\subsection{Related Work}
	Prior work on orbital edge networking, stochastic scheduling, and fault-tolerant computing spans three threads. Early SEC papers framed LEO shells as distributed edge tiers and characterized their link geometry. Denby and Lucia \cite{denby2020orbital} introduced orbital edge computing to filter sensor streams onboard. Tang \emph{et al.} \cite{tang2021computation} modeled hybrid LEO cloud-edge offloading for delay-energy balance, and Zhang \emph{et al.} \cite{zhang2024partial} extended this to three-tier partial offloading. Link analyses modeled intra-plane inter-satellite link (ISL) spacing in Starlink-class shells \cite{chaudhry2021laser}, while 3GPP TR 38.811 specified Ka-band non-terrestrial channel budgets \cite{3gpp38811}. Although these architectures establish orbital computing and link modeling, they assume error-free onboard processors and omit transient soft errors from space radiation.

	A second line applied stochastic control and learning to random arrivals, orbital motion, and limited power. Building on Lyapunov drift-plus-penalty control for energy-harvesting edge nodes \cite{mao2016dynamic, neely2010stochastic}, Huang \emph{et al.} \cite{huang2019green} designed energy-conscious LEO-IoT data collection. Later studies paired queue stability with reinforcement learning and peer sharing: Lyu \emph{et al.} \cite{lyu2023optimal} built multi-agent learning for collaborative LEO-IoT offloading, Zhang \emph{et al.} \cite{zhang2024dynamic} optimized user association and offloading, Tang \emph{et al.} \cite{tang2024stochastic} coupled Lyapunov control with learning-based scheduling, Zhang \emph{et al.} \cite{zhang2024peer} designed energy-efficient peer offloading, and Cheng \emph{et al.} \cite{cheng2025energy} studied energy-constrained satellite-terrestrial computing. Recent works added spacecraft hardware constraints: Li \emph{et al.} \cite{li2024battery} embedded battery aging into SEC scheduling, Wang \emph{et al.} \cite{wang2026temperature} scheduled workloads under thermal and energy caps, and Erol and Mahajan \cite{erol2026equinox} built decentralized scheduling under battery and thermal headroom. While these methods advance queue stability, battery health, and thermal safety, their compute models assume lower clocks save energy without penalizing reliability inside proton hotspots.

	\begin{figure}[!t]
		\centering
		\includegraphics[width=\columnwidth]{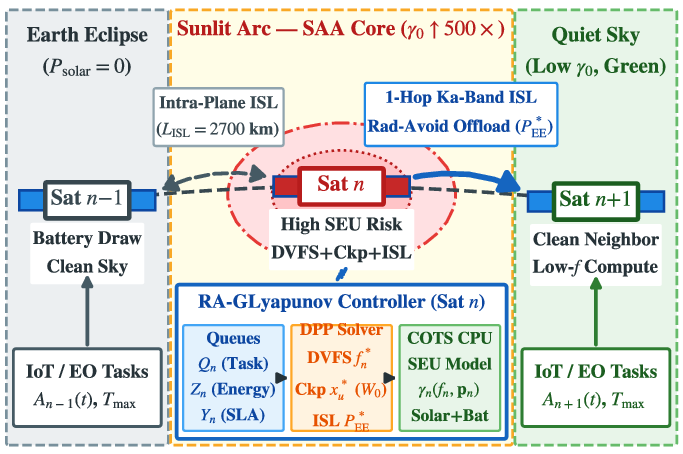}
		\caption{Cooperating LEO orbital plane crossing Earth eclipse, the SAA core, and quiet sky. Satellite $n$ inside the SAA runs RA-GLyapunov to coordinate DVFS, Lambert-$W_0$ checkpointing, and one-hop Ka-band ISL offloading to clean neighbor $n+1$.}
		\label{fig:arch}
	\end{figure}

	In a parallel track, space-radiation and embedded-systems studies examined soft errors and checkpointing. Starlink telemetry in Shah \emph{et al.} \cite{shah2024global} mapped ionizing flux peaks across the SAA and polar belts at 550\,km, and Frias-Dominguez \emph{et al.} \cite{frias2025radiation} characterized radiation-induced crashes in COTS SoCs. For real-time DVFS chips, Zhu and Aydin \cite{zhu2009reliability} modeled exponential soft-error growth under voltage scaling. In queueing theory, Young \cite{young1974first} approximated the optimal checkpoint interval, while Gelenbe \cite{gelenbe1979optimum} and Nicola and van Spanje \cite{nicola1990comparative} formulated renewal checkpointing models under random breakdowns. Yet these reliability analyses consider isolated terrestrial chips and leave out orbital flux maps, eclipse battery limits, and cooperative peer offloading across satellite links.

	\subsection{Research Gap, Contributions, and Organization}
	Prior orbital offloading designs omit the coupling among spatial radiation, voltage-scaled soft errors, and rollback waste, whereas embedded fault-tolerance studies analyze isolated chips without peer links. When a satellite enters the SAA core, however, its intra-plane neighbor 2700\,km away sits outside the high-flux belt and can execute offloaded work at low, power-saving clocks (Fig.~\ref{fig:arch}).

	To address this coupling, we propose \emph{RA-GLyapunov}, an online radiation-aware controller for cooperating LEO edge planes. First, we build a coupled electro-radiation queueing model combining orbital kinematics, spatial SAA and polar flux maps, exponential DVFS--SEU rates, renewal checkpointing, aggregate-airtime Ka-band ISLs, and eclipse battery causality to derive effective throughput, wasted recomputation energy, segment risk, and segment-independent task rollback metrics. Second, we prove exact unique principal-branch Lambert-$W$ optima for both onboard checkpointing (with write energy and leakage) and dual-node weighted Ka-band ISL transmit power under remaining slot airtime caps, achieving sub-millisecond per-slot complexity. Third, we design a perturbed quadratic Lyapunov controller that removes idle stalling across quiet and high-flux arcs without ad-hoc fallbacks, and prove $O(1/\sqrt{T})$ mean-rate stability, zero long-term SLA violation, and a $V$-independent $[O(1/V), O(V)]$ optimality bound via $M$-slot frame drift for quasi-periodic orbits. Fourth, we evaluate the framework across paired five-seed single-orbit runs, five-orbit battery survival trials, SAA storm sweeps, and Lyapunov trade-off tests against four baselines, confirming simultaneous reductions in wasted energy, soft-error exposure, and latency alongside zero-outage multi-orbit battery reserves.

	The remainder of this paper is organized as follows. Section~II develops the coupled orbital, radiation, checkpointing, ISL, and battery model. Section~III formulates the energy minimization problem and perturbed Lyapunov decomposition. Section~IV derives the closed-form Lambert-$W_0$ theorems, online algorithm, and frame-drift guarantees. Section~V evaluates performance against four benchmarks across single-node, single-orbit, and multi-orbit tests, and Section~VI concludes.

	\section{System Model}
	Consider an inclined circular LEO plane of $N$ cooperating edge satellites indexed by $n \in \mathcal{N} = \{0, 1, \dots, N-1\}$ (Fig.~\ref{fig:arch}). Time proceeds in slots $t \in \{0, 1, \dots, T-1\}$ of length $\tau$. Each node receives ground IoT and Earth-observation tasks, buffers them in a FIFO queue, and connects to its two permanent intra-plane neighbors $\mathcal{N}_n = \{(n-1)\bmod N, (n+1)\bmod N\}$ over bidirectional Ka-band ISLs. Table~\ref{tab:notation} compiles all notations, variables, and indices.

	\begin{table*}[!t]
		\centering
		\caption{Summary of Key Notations, Variables, and Indices}
		\label{tab:notation}
		\resizebox{\textwidth}{!}{%
			\begin{tabular}{@{}llll@{}}
				\toprule
				\textbf{Symbol / Index} & \textbf{Physical Meaning and Units} & \textbf{Symbol / Index} & \textbf{Physical Meaning and Units} \\
				\midrule
				$n, m \in \mathcal{N}$ & Satellite index and neighbor index in $\mathcal{N}_n$ & $A_n(t), D_k, \rho_c, T_{\max}$ & Arrivals [Mbits], task size [Mbits], density [cyc/b], deadline [s] \\
				$t, k$ & Time-slot index ($0 \le t < T$) and task index & $a_{n,n}(t), a_{n,m}(t)$ & Tasks kept onboard vs. dispatched one-hop to neighbor $m$ \\
				$\text{loc}, \text{eff}, \text{ckp}$ & Onboard, post-SEU effective, and checkpoint subscripts & $s_n(t), \tau_{\text{loc},n}(t)$ & Useful onboard bits drained [Mbits] and active time [s] \\
				$\text{tx}, \text{rx}, \text{ISL}$ & Ka-band ISL transmit, receive, and link subscripts & $L_{\text{ISL}}, B_{\text{ISL}}, g_{\text{ISL}}, \alpha_{\text{ISL}}$ & ISL distance [m], bandwidth [Hz], gain, SNR per Watt [$\text{W}^{-1}$] \\
				$\text{stat}, \text{PA}, \text{RF}$ & Static CPU leakage, amplifier, and RF chain subscripts & $P_{n,m,k}, P_{\text{EE}}^*, R_{n,m}, \tau_{\text{rem}}$ & ISL TX power [W], opt. power [W], rate [Mb/s], rem. airtime [s] \\
				$H, i, \Omega_0, R_{\text{orb}}, T_{\text{orb}}$ & Altitude [km], incl., RAAN [deg], radius [km], period [s] & $\eta_{\text{PA}}, P_{\text{RF,tx}}, P_{\text{RF,rx}}$ & PA efficiency and active TX/RX RF circuit powers [W] \\
				$\mathbf{p}_n(t) = (\phi_n, \psi_n)$ & Sub-satellite latitude and longitude [deg] of node $n$ & $E_n^{\text{tot}}, E_n^{\text{solar}}, \bar{E}_{\text{solar}}, B_n$ & Slot energy, solar harvest, avg. budget, battery [J] \\
				$\mathbb{I}_{\text{sun},n}(t), \beta_{\text{ecl}}$ & Sunlight indicator ($1/0$) and orbital eclipse fraction & $Q_n(t), Z_n(t), Y_n(t)$ & Task queue [Mbits], virtual energy [J], SLA queue [Mbits] \\
				$\gamma_0(\mathbf{p}_n), \gamma_n(f_n,\mathbf{p}_n)$ & Baseline (at $f_{\max}$) and DVFS-scaled SEU rate [$\text{s}^{-1}$] & $V, \beta_{\text{rad}}, \theta_Q, w_Z, w_Y, w_n$ & Trade-off, dispatch, shift, virtual weights, node weight $V+w_Z Z_n$ \\
				$f_n(t) \in \mathcal{F}, d$ & COTS CPU clock frequency [Hz] and DVFS sensitivity & $\mu_{\text{mb}}^{\text{eff}}, \mu_{\text{ideal}}, P_{\text{comp}}^{\text{avg}}$ & Effective and ideal throughputs [Mb/s], avg. compute power [W] \\
				$\kappa, P_{\text{stat}}, P_{\text{base}}$ & Capacitance [$\text{W}\cdot\text{s}^3$], static and baseline CPU power [W] & $e_{\text{eff}}, e_{\text{ideal}}, e_{\text{wasted}}$ & Effective, ideal, and wasted compute energy [J/Mbit] \\
				$x_{u,n}(t), \delta_c, \delta_r, E_{\text{ckp}}$ & Ckp interval, commit/rollback times [s], ckp energy [J] & $\mathbb{E}[T_{\text{seg}}], p_{\text{fail}}, p_{\text{task\_rb}}, \nu_{\text{SEU}}$ & Segment time [s], seg. SEU prob., task rollback prob., SEUs/Mb \\
				\bottomrule
		\end{tabular}}
	\end{table*}

	\subsection{Orbital Kinematics, Eclipse Cycle, and Radiation Flux Map}
	At altitude $H$ above Earth's mean radius $R_E$, the orbital radius is $R_{\text{orb}} = R_E + H$ and the Keplerian period is $T_{\text{orb}} = 2\pi\sqrt{R_{\text{orb}}^3/\mu_E}$, where $\mu_E$ denotes Earth's gravitational parameter, $\omega_{\text{orb}} = 2\pi/T_{\text{orb}}$ is the orbital angular rate, and $\Delta u = 2\pi/N$ is the uniform inter-satellite spacing. At elapsed time $t_{\text{s}} = t\tau$, satellite $n$'s argument of latitude is $u_n(t) = (n\Delta u + \omega_{\text{orb}} t_{\text{s}}) \bmod 2\pi$ in radians. Converting spherical coordinates to degrees gives sub-satellite latitude $\phi_n(t) = \frac{180^\circ}{\pi}\arcsin(\sin i_{\text{rad}} \sin u_n(t)) \in [-i, i]$ and longitude $\psi_n(t) = \text{wrap}_{[-180^\circ, 180^\circ]}\big(\frac{180^\circ}{\pi}(\Omega_{0,\text{rad}} - \omega_E t_{\text{s}} + \text{atan2}(\cos i_{\text{rad}} \sin u_n(t), \cos u_n(t)))\big) \in [-180^\circ, 180^\circ]$, where $i_{\text{rad}}$ is the orbital inclination in radians ($i$ in degrees), $\Omega_{0,\text{rad}}$ is the initial ascending-node longitude in radians ($\Omega_0$ in degrees), $\omega_E$ is Earth's sidereal rotation rate, and $\text{wrap}_{[-180^\circ, 180^\circ]}(\cdot)$ maps angles into $[-180^\circ, 180^\circ]$. Under a cylindrical Earth-shadow model with eclipse fraction $\beta_{\text{ecl}} \in (0, 1)$, node $n$ sits in sunlight when $\mathbb{I}_{\text{sun},n}(t) = \mathbb{I}\{|u_n(t) - \pi| > \pi\beta_{\text{ecl}}\}$ and enters zero-solar eclipse otherwise.

	Starlink telemetry at 550\,km reveals a quiet cosmic-ray floor, a localized trapped-proton hotspot centered on the SAA, and elevated polar horns \cite{shah2024global}. At sub-satellite coordinate $\mathbf{p}_n(t) = (\phi_n(t), \psi_n(t))$ in degrees, the baseline SEU rate at maximum clock frequency $f_{\max}$ is modeled as $\gamma_0(\mathbf{p}_n(t)) = \gamma_0^{\text{quiet}}[1 + (M_{\text{SAA}} - 1)\Phi_{\text{SAA}}(\mathbf{p}_n) + (M_{\text{pol}} - 1)\Phi_{\text{pol}}(\phi_n)]$, where $\gamma_0^{\text{quiet}}$ is the quiet LEO background SEU rate, $M_{\text{SAA}}$ and $M_{\text{pol}}$ are the peak SAA and polar multipliers, $\Phi_{\text{SAA}}(\mathbf{p}_n) = \exp\!\big(-\frac{1}{2}[(\phi_n - \phi_{\text{SAA}})^2/\sigma_{\phi}^2 + (\Delta\psi_n)^2/\sigma_{\psi}^2]\big)$ describes the Gaussian SAA core centered at $(\phi_{\text{SAA}}, \psi_{\text{SAA}})$ with spreads $(\sigma_\phi, \sigma_\psi)$ and wrapped offset $\Delta\psi_n = \text{wrap}_{[-180^\circ,180^\circ]}(\psi_n - \psi_{\text{SAA}})$, and $\Phi_{\text{pol}}(\phi_n) = \exp\!\big(-\frac{1}{2}[(i - |\phi_n|)/\sigma_{\text{pol}}]^2\big)$ models polar horns of width $\sigma_{\text{pol}}$ since $|\phi_n| \le i$.

	\subsection{DVFS--SEU Coupling and Unreliable-Server Checkpointing}
	Each satellite processes tasks on a COTS chip supporting discrete DVFS frequencies $f_n(t) \in \mathcal{F} \subset [f_{\min}, f_{\max}]$. Under the standard CMOS power law \cite{mao2016dynamic, tang2021computation}, baseline active compute power (excluding checkpoint write bursts) is $P_{\text{base}}(f_n) = \kappa f_n^3 + P_{\text{stat}}$, where $\kappa$ is the effective switched capacitance and $P_{\text{stat}}$ is the active static SoC power. Ideal power gating ($P_{\text{idle}} = 0$) is assumed during the idle interval $\tau - \tau_{\text{loc},n}(t)$, where $\tau_{\text{loc},n}(t)$ is active compute duration; nonzero idle leakage would add a scheduling-independent constant offset without altering our analytical derivations.

	Reducing $f_n$ scales down supply voltage, which lowers transistor critical charge and elevates soft-error susceptibility. Following the exponential fault model of Zhu and Aydin \cite{zhu2009reliability}, the Poisson SEU rate at frequency $f_n$ and orbital position $\mathbf{p}_n(t)$ is $\gamma_n(f_n, \mathbf{p}_n(t)) = \gamma_0(\mathbf{p}_n(t))\cdot 10^{d(f_{\max} - f_n)/(f_{\max} - f_{\min})}$, where $f_{\min}$ and $f_{\max}$ bound the clock range and $d > 0$ is the hardware voltage-sensitivity exponent.

	In each slot, satellite $n$ chooses between two execution modes. Under \emph{Mode~0 (No Checkpointing)}, a task of mean volume $\bar{D}$ Mbits (requiring $\bar{C} = \bar{D}\rho_c \times 10^6$ CPU cycles at computational density $\rho_c$ cycles/bit) executes as one unprotected block of mean duration $T_{\text{atom}}(f_n) = \bar{C}/f_n$ with zero checkpoint overhead ($\delta_c = 0, E_{\text{ckp}} = 0$); any SEU triggers recovery delay $\delta_r$ and restarts the whole task. Because $e^{\gamma T}$ is convex, evaluating Mode~0 at $\bar{D}$ yields a conservative lower bound on random-size rollback time by Jensen's inequality. Under \emph{Mode~1 (Adaptive Checkpointing)}, execution is divided into segments of useful duration $x_{u,n}(t) \in [x_{u,\min}, x_{u,\max}]$, each ending in a state snapshot requiring commit time $\delta_c$ and write energy $E_{\text{ckp}}$ \cite{gelenbe1979optimum, nicola1990comparative}; an SEU inside $x_{u,n} + \delta_c$ incurs rollback delay $\delta_r$ and repeats only the active segment.

	Following the renewal model \cite{gelenbe1979optimum, nicola1990comparative}, hardware watchdogs and error-correcting memory detect transient SEUs at delay $\delta_r$ (omitting silent data corruption, nested faults during $\delta_r$, and partial write energy on aborted commits; hard SoC reboots in \cite{frias2025radiation} further favor keeping SAA runtime brief or offloaded). Let time to the next SEU be exponential with rate $\gamma_n = \gamma_n(f_n, \mathbf{p}_n)$. A Mode~1 segment commits on its first try with probability $e^{-\gamma_n(x_u+\delta_c)}$ in time $x_u + \delta_c$; else an SEU hits at mean time $\frac{1}{\gamma_n} - \frac{(x_u+\delta_c)e^{-\gamma_n(x_u+\delta_c)}}{1 - e^{-\gamma_n(x_u+\delta_c)}}$, adds $\delta_r$, and renews the segment. Solving this recursion gives the mean commit time \cite{nicola1990comparative}:
	\begin{equation}
		\mathbb{E}\big[T_{\text{seg}}(f_n, x_u, \gamma_n)\big] = \left(\frac{1}{\gamma_n} + \delta_r\right)\left(e^{\gamma_n (x_u + \delta_c)} - 1\right),
		\label{eq:E_Tseg}
	\end{equation}
	where $x_u$ is useful segment length, $\delta_c$ is commit time, $\delta_r$ is rollback delay, and $\mathbb{E}[T_{\text{seg}}] \to x_u$ as $\gamma_n \to 0, \delta_c = 0$.

	Each committed segment finishes $f_n x_u$ useful cycles over $\mathbb{E}[T_{\text{seg}}]$, so post-SEU effective throughput is $\mu_{\text{mb}}^{\text{eff}}(f_n, x_u, \gamma_n) =\allowbreak f_n x_u /\allowbreak (\rho_c \cdot 10^6 \cdot \mathbb{E}[T_{\text{seg}}(f_n, x_u, \gamma_n)])$ (versus ideal $\mu_{\text{ideal}}(f_n) = f_n/(\rho_c 10^6)$), where $\rho_c$ is cycle density in cycles/bit and $10^6$ converts bits to Mbits. Drawing $P_{\text{base}}(f_n)$ during work and rollbacks plus snapshot write energy $E_{\text{ckp}}$ per committed segment yields average compute power $P_{\text{comp}}^{\text{avg}}(f_n, x_u, \gamma_n) =\allowbreak P_{\text{base}}(f_n) + E_{\text{ckp}}/\mathbb{E}[T_{\text{seg}}(f_n, x_u, \gamma_n)]$. Effective energy per useful Mbit, $e_{\text{eff}} = P_{\text{comp}}^{\text{avg}}/\mu_{\text{mb}}^{\text{eff}}$, decomposes into radiation-free ideal energy $e_{\text{ideal}}(f_n) = \rho_c 10^6 P_{\text{base}}(f_n)/f_n$ and wasted rollback and checkpoint overhead $e_{\text{wasted}} = e_{\text{eff}} - e_{\text{ideal}} \ge 0$. Over exposure window $x_u + \delta_c$, the per-segment first-attempt SEU probability is $p_{\text{fail}}(f_n, x_u, \gamma_n) = 1 - e^{-\gamma_n(x_u + \delta_c)}$. Because $p_{\text{fail}}$ shrinks with smaller $x_u$, Section~V also evaluates two segment-independent metrics: expected SEUs per useful Mbit $\nu_{\text{SEU}} = \gamma_n / \mu_{\text{mb}}^{\text{eff}}$ and average-task rollback probability $p_{\text{task\_rb}} = 1 - \exp\!\big(-\gamma_n \frac{\bar{D}\rho_c 10^6}{f_n}(1 + \frac{\delta_c}{x_u})\big)$, where over-slicing $x_u$ raises exposure via $\delta_c/x_u$. Mode~0 uses (\ref{eq:E_Tseg}) and the above expressions for $\mu_{\text{mb}}^{\text{eff}}$, $P_{\text{comp}}^{\text{avg}}$, and $p_{\text{fail}}$ with $x_u = T_{\text{atom}}(f_n)$, $\delta_c = 0$, $E_{\text{ckp}} = 0$, and $p_{\text{task\_rb}} = p_{\text{fail}}$.

	\subsection{One-Hop Ka-Band ISL Communication Model}
	Adjacent intra-plane satellites $n$ and $m \in \mathcal{N}_n$ maintain permanent line-of-sight at chord length $L_{\text{ISL}} = 2 R_{\text{orb}}\sin(\pi/N)$ \cite{chaudhry2021laser}. Under 3GPP TR 38.811 Ka-band free-space propagation \cite{3gpp38811} at carrier frequency $f_c$ (wavelength $\lambda_c = c/f_c$, with light speed $c$) and antenna gains $G_{\text{tx}}, G_{\text{rx}}$, linear channel power gain is $g_{\text{ISL}} = G_{\text{tx}}G_{\text{rx}}/(\frac{4\pi L_{\text{ISL}}}{\lambda_c})^2$, and receiver thermal noise over bandwidth $B_{\text{ISL}}$ is $N_{\text{noise}} = k_B T_{\text{sys}} B_{\text{ISL}}$, where $k_B$ is Boltzmann's constant and $T_{\text{sys}}$ is noise temperature. At RF transmit power $P_{n,m,k} \in [0, P_{\text{ISL}}^{\max}]$ for task $k$, the achievable rate in Mbits/s is $R_{n,m}(P_{n,m,k}) = (B_{\text{ISL}}/10^6)\log_2(1 + (g_{\text{ISL}}/N_{\text{noise}})P_{n,m,k})$, where $P_{\text{ISL}}^{\max}$ is the RF power ceiling and $g_{\text{ISL}}/N_{\text{noise}}$ is the channel SNR per Watt. Task $k$ of size $D_k$ Mbits transferred from $n$ to $m$ occupies airtime $\tau_{\text{tx},k} \triangleq \tau_{\text{tx},n,m,k} = D_k / R_{n,m}(P_{n,m,k})$, subject to the aggregate slot airtime cap $\sum_{k \to (n,m)} \tau_{\text{tx},k} \le \tau$. Total link TX and RX energies on $(n, m)$ are $E_{\text{tx},n,m} = \sum_k \tau_{\text{tx},k}(P_{n,m,k}/\eta_{\text{PA}} + P_{\text{RF,tx}})$ and $E_{\text{rx},m,n} = \sum_k \tau_{\text{tx},k} P_{\text{RF,rx}}$, where $\eta_{\text{PA}} \in (0, 1]$ is power amplifier (PA) efficiency and $P_{\text{RF,tx}}, P_{\text{RF,rx}}$ are active TX and RX RF circuit powers. One-hop forwarding adds propagation delay $L_{\text{ISL}}/c$ plus $\tau_{\text{tx},k}$ to end-to-end task latency.

	\subsection{Task Queueing, Solar Harvesting, and Battery Dynamics}
	In slot $t$, ground tasks arrive at node $n$ as a Poisson stream of mean rate $\lambda_{\text{task}}$ tasks/slot with sizes $D_k \sim \mathcal{U}[D_{\min}, D_{\max}]$ and aggregate volume $A_n(t) = \sum_k D_k$ Mbits. Each arriving task is kept onboard or forwarded one-hop to a neighbor under $a_{n,n}(t) + \sum_{m \in \mathcal{N}_n} a_{n,m}(t) = A_n(t)$ with $a_{n,j}(t) \ge 0$, where $a_{n,n}(t)$ is the arriving volume kept onboard satellite $n$ and $a_{n,m}(t)$ is the volume dispatched to neighbor $m \in \mathcal{N}_n$. Tasks received over ISL enter the receiver's FIFO with no second hop, eliminating multi-hop ping-pong loops.

	With active compute duration $\tau_{\text{loc},n}(t) \in [0, \tau]$, onboard drained bits are $s_n(t) = \min(Q_n(t) + a_{n,n}(t) + \sum_{m \in \mathcal{N}_n} a_{m,n}(t),\allowbreak\, \tau_{\text{loc},n}(t)\allowbreak \mu_{\text{mb}}^{\text{eff}}(f_n, x_{u,n}, \gamma_n))$, and onboard compute energy is $E_{\text{loc},n}(t) =\allowbreak \tau_{\text{loc},n}(t)\allowbreak P_{\text{comp}}^{\text{avg}}(f_n, x_{u,n}, \gamma_n)$. Because $s_n(t)$ never exceeds available backlog, the task queue evolves with zero boundary clipping:
	\begin{equation}
		Q_n(t\!+\!1) = Q_n(t) + a_{n,n}(t) + \!\!\sum_{m \in \mathcal{N}_n}\!\! a_{m,n}(t) - s_n(t) \ge 0,
		\label{eq:Q_evol}
	\end{equation}
	where $Q_n(t)$ is satellite $n$'s buffered workload in Mbits at slot start, $\sum_{m \in \mathcal{N}_n} a_{m,n}(t)$ is incoming peer-offloaded volume, and $s_n(t)$ is useful onboard service. Each task carries an end-to-end deadline $T_{\max}$ covering transfer, queueing, and post-SEU compute. Node $n$'s total slot energy combines compute and ISL communication as $E_n^{\text{tot}}(t) = E_{\text{loc},n}(t) + \sum_{m \in \mathcal{N}_n}(E_{\text{tx},n,m}(t) + E_{\text{rx},n,m}(t))$, where $E_{\text{loc},n}(t)$ is onboard compute energy and $E_{\text{tx},n,m}, E_{\text{rx},n,m}$ follow Section~II-C. Solar arrays supply $E_n^{\text{solar}}(t) = \mathbb{I}_{\text{sun},n}(t) P_{\text{solar}} \tau$ per slot, where $P_{\text{solar}}$ is sunlit payload power and $\bar{E}_{\text{solar}} = (1 - \beta_{\text{ecl}})P_{\text{solar}}\tau$ is the orbit-averaged sustainable ceiling. Physical battery charge $B_n(t) \in [0, B_{\max}]$ satisfies energy causality $E_n^{\text{tot}}(t) \le B_n(t) + E_n^{\text{solar}}(t)$ (a depleted node halts active compute and TX until solar recharge, logged as an outage slot) and updates via $B_n(t+1) = \text{clip}(B_n(t) + E_n^{\text{solar}}(t) - E_n^{\text{tot}}(t),\, 0,\, B_{\max})$, where $B_{\max}$ is battery capacity and $\text{clip}(u, 0, B_{\max}) = \min(\max(u, 0), B_{\max})$.

	\section{Problem Formulation and Perturbed Lyapunov Decomposition}
	Let $\boldsymbol{\alpha}(t) = \{a_{n,j}, P_{n,m,k}, f_n, x_{u,n}, \tau_{\text{loc},n}\}_{n \in \mathcal{N}}$ denote the slot-$t$ decision vector. We minimize long-term average constellation energy subject to queue stability, orbit-averaged solar balance, and segment soft-error reliability:
	\begin{align}
		\mathcal{P}_0:\; &\min_{\{\boldsymbol{\alpha}(t)\}}\; \overline{E} \triangleq \lim_{T \to \infty} \frac{1}{T} \sum_{t=0}^{T-1} \sum_{n \in \mathcal{N}} \mathbb{E}\big[E_n^{\text{tot}}(t)\big] \label{eq:P0_obj} \\
		\text{s.t.}\; & \lim_{T \to \infty} \frac{1}{T} \sum_{t=0}^{T-1} \mathbb{E}\big[Q_n(t)\big] < \infty, \;\forall n, \label{eq:P0_c1} \\
		& \lim_{T \to \infty} \frac{1}{T} \sum_{t=0}^{T-1} \mathbb{E}\big[E_n^{\text{tot}}(t) - \bar{E}_{\text{solar}}\big] \le 0, \;\forall n, \label{eq:P0_c2} \\
		& \lim_{T \to \infty} \frac{\sum_{t=0}^{T-1} \mathbb{E}\big[s_n(t)p_{\text{fail},n}(t)\big]}{\sum_{t=0}^{T-1} \mathbb{E}\big[s_n(t)\big]} \le \epsilon_{\max}, \;\forall n, \label{eq:P0_c3} \\
		& f_n(t) \in \mathcal{F},\; x_{u,n}(t) \in [x_{u,\min}, x_{u,\max}] \cup \{\text{M0}\}, \label{eq:P0_c4} \\
		& P_{n,m,k}(t) \in [0, P_{\text{ISL}}^{\max}],\; \sum_{k \to (n,m)}\!\tau_{\text{tx},k} \le \tau, \label{eq:P0_c5} \\
		& \tau_{\text{loc},n} \in [0, \tau],\; E_n^{\text{tot}}(t) \le B_n(t)\!+\!E_n^{\text{solar}}(t), \label{eq:P0_c6}
	\end{align}
	where $\overline{E}$ is long-term average constellation energy per slot, $\epsilon_{\max}$ is the maximum allowed work-weighted segment SEU probability, $\text{M0}$ denotes Mode~0 (no checkpointing), and dispatch conservation $a_{n,n}(t) + \sum_{m \in \mathcal{N}_n} a_{n,m}(t) = A_n(t)$ with $a_{n,j}(t) \ge 0$ holds in each slot. Constraint (\ref{eq:P0_c1}) ensures mean-rate queue stability, (\ref{eq:P0_c2}) keeps average energy draw within the sustainable solar harvest $\bar{E}_{\text{solar}}$, (\ref{eq:P0_c3}) enforces the soft-error SLA, and (\ref{eq:P0_c4})--(\ref{eq:P0_c6}) impose hardware, link-airtime, and battery causality bounds.

	Because $\mathcal{P}_0$ is non-convex across an infinite horizon with unknown arrivals and quasi-periodic orbital radiation, we introduce two virtual queues per satellite \cite{neely2010stochastic}:
	\begin{align}
		Z_n(t+1) &= \max\!\big[0,\, Z_n(t) + E_n^{\text{tot}}(t) - \bar{E}_{\text{solar}}\big], \label{eq:Z_evol} \\
		Y_n(t+1) &= \max\!\big[0,\, Y_n(t) + s_n(t)(p_{\text{fail},n}(t) - \epsilon_{\max})\big], \label{eq:Y_evol}
	\end{align}
	where $Z_n(t)$ tracks cumulative energy debt above $\bar{E}_{\text{solar}}$ in Joules and $Y_n(t)$ tracks cumulative reliability SLA deficit in Mbits. Mean-rate stability of $Z_n(t)$ and $Y_n(t)$ guarantees (\ref{eq:P0_c2}) and (\ref{eq:P0_c3}) \cite{neely2010stochastic}.

	\subsection{Perturbed Quadratic Lyapunov Function}
	Unshifted Lyapunov control ($L = \frac{1}{2}\sum_n Q_n^2$) causes \emph{idle stalling}: whenever $Q_n(t) < V e_{\text{eff}}$, the processor remains idle while queued tasks approach deadline $T_{\max}$. To eliminate stalling across both quiet sky and peak SAA without breaking exact drift minimization, we define the \emph{perturbed quadratic Lyapunov function} \cite{neely2010stochastic} over state vector $\boldsymbol{\Theta}(t) = \{Q_n(t), Z_n(t), Y_n(t)\}_{n \in \mathcal{N}}$ as $L(\boldsymbol{\Theta}(t)) = \frac{1}{2}\sum_{n \in \mathcal{N}}[(Q_n+\theta_Q)^2 + w_Z Z_n^2 + w_Y Y_n^2]$, where $w_Z, w_Y > 0$ normalize physical units across Mbits and Joules, $V > 0$ tunes the energy-delay trade-off, and $\theta_Q = V e_{\text{eff}}^{\text{SAA}}$ is a constant shift equal to $V$ times the worst-case optimal onboard energy per Mbit at the SAA core. Whenever $Z_n = Y_n = 0$ and $Q_n > 0$, we have $Q_n + \theta_Q > V e_{\text{eff}}^{\min}(\mathbf{p}_n)$ everywhere along the orbit, so queued work triggers immediate compute without any ad-hoc fallback rule.

	Let $\Delta(\boldsymbol{\Theta}(t)) = \mathbb{E}[L(\boldsymbol{\Theta}(t+1)) - L(\boldsymbol{\Theta}(t)) \mid \boldsymbol{\Theta}(t)]$ be the one-slot conditional drift. Squaring $\tilde{Q}_n = Q_n + \theta_Q$ via zero-clipping identity (\ref{eq:Q_evol}) (Appendix~C) introduces zero $\theta_Q$-dependent drift error and bounds the drift-plus-penalty (DPP) expression by
	\begin{align}
		&\Delta(\boldsymbol{\Theta}(t)) + V \sum_{n \in \mathcal{N}} \mathbb{E}\big[E_n^{\text{tot}}(t) \mid \boldsymbol{\Theta}(t)\big] \le B_0 \nonumber \\
		&\; + \sum_{n \in \mathcal{N}} \mathbb{E}\Big[\big(Q_n(t)+\theta_Q\big)\Big(a_{n,n}(t) + \sum_{m \in \mathcal{N}_n} a_{m,n}(t) - s_n(t)\Big) \nonumber \\
		&\; + w_n(t)\,E_n^{\text{tot}}(t) - w_Z Z_n(t)\bar{E}_{\text{solar}} \nonumber \\
		&\; + w_Y Y_n(t)\,s_n(t)\big(p_{\text{fail},n}(t) - \epsilon_{\max}\big) \,\Big|\, \boldsymbol{\Theta}(t)\Big],
		\label{eq:dpp_bound}
	\end{align}
	where $w_n(t) \triangleq V + w_Z Z_n(t)$ is node $n$'s effective energy price and $B_0 < \infty$ is a finite constant independent of $V$ and $\theta_Q$ derived in Appendix~C.

	Minimizing the right-hand side of (\ref{eq:dpp_bound}) separates each slot into two decoupled subproblems. In \emph{Subproblem~1 (Onboard Compute Control)}, satellite $n$ chooses clock $f_n(t)$, checkpoint setting $x_{u,n}(t)$, and active duration $\tau_{\text{loc},n}(t) \in [0, \tau]$ to minimize
	\begin{align}
		J_{\text{loc},n} &= w_n(t) E_{\text{loc},n}(t) - \big(Q_n(t)+\theta_Q\big) s_n(t) \nonumber \\
		&\quad + w_Y Y_n(t) s_n(t)\big(p_{\text{fail},n}(t) - \epsilon_{\max}\big),
		\label{eq:sub1_obj}
	\end{align}
	where the first term penalizes active compute energy weighted by $w_n(t)$, the second rewards useful backlog drainage $s_n(t)$, and the third penalizes excess segment fault risk when $Y_n(t) > 0$. In \emph{Subproblem~2 (One-Hop ISL Dispatch and Power Control)}, for each arriving task $D_k$ at node $n$, the controller selects destination $j \in \{n\} \cup \mathcal{N}_n$ and transmit power $P_{n,m,k}(t)$ under aggregate airtime cap (\ref{eq:P0_c5}) to minimize combined admission and link-energy cost.

	\section{Online Solver, Analytical Theorems, and Stability Guarantees}
	We now derive exact closed-form solutions for the continuous controls in both subproblems, assemble the per-slot algorithm, and prove its frame-drift guarantees.

	\subsection{Subproblem 1: Closed-Form Checkpointing and DVFS Selection}
	For any fixed clock $f_n \in \mathcal{F}$ and SEU rate $\gamma_n = \gamma_n(f_n, \mathbf{p}_n(t)) > 0$, substituting (\ref{eq:E_Tseg}), $\mu_{\text{mb}}^{\text{eff}}$, and $P_{\text{comp}}^{\text{avg}}$ into $e_{\text{eff}} = P_{\text{comp}}^{\text{avg}}/\mu_{\text{mb}}^{\text{eff}}$ yields
	\begin{equation}
		e_{\text{eff}} = \tfrac{\rho_c 10^6}{f_n x_u}\!\Big[A(f_n,\gamma_n)\big(e^{\gamma_n(x_u+\delta_c)}-1\big)+E_{\text{ckp}}\Big],
		\label{eq:e_eff_expanded}
	\end{equation}
	where $A(f_n, \gamma_n) \triangleq P_{\text{base}}(f_n)(\frac{1}{\gamma_n} + \delta_r) > 0$ collects baseline power and fault recovery overhead, and $\rho_c, \delta_c, E_{\text{ckp}}$ are the workload density and checkpoint parameters from Section~II-B.

	\begin{theorem}[Exact Optimal Checkpoint Interval]
		For any fixed $f_n > 0$, $\gamma_n > 0$, $\delta_c > 0$, and $E_{\text{ckp}} \ge 0$, $e_{\text{eff}}(f_n, x_u, \gamma_n)$ in (\ref{eq:e_eff_expanded}) is unimodal on $x_u \in (0, \infty)$ and attains its unique global minimum at
		\begin{equation}
			x_u^*(f_n, \gamma_n) = \frac{1 + W_0\!\left(\left(\frac{E_{\text{ckp}}}{A(f_n, \gamma_n)} - 1\right) e^{-(1 + \gamma_n \delta_c)}\right)}{\gamma_n},
			\label{eq:lambertw_ckp}
		\end{equation}
		where $W_0(\cdot)$ is the principal branch of the Lambert-$W$ function \cite{corless1996lambert} and $A(f_n, \gamma_n)$ is defined below (\ref{eq:e_eff_expanded}). On $[x_{u,\min}, x_{u,\max}]$, the constrained optimum is $\text{clip}(x_u^*(f_n, \gamma_n), x_{u,\min}, x_{u,\max})$.
	\end{theorem}
	\begin{proof}
		See Appendix~A.
	\end{proof}

	\begin{remark}[Link to Young's Classical Formula]
		When $E_{\text{ckp}} = 0$ and $\gamma_n \delta_c \ll 1$, expanding $W_0(-e^{-(1+\epsilon)}) \approx -1 + \sqrt{2\epsilon}$ in (\ref{eq:lambertw_ckp}) gives $x_u^* \approx \sqrt{2\delta_c/\gamma_n}$, recovering Young's low-fault formula \cite{young1974first} while remaining exact under high radiation, write energy, and static leakage.
	\end{remark}

	When $Y_n(t) = 0$, (\ref{eq:lambertw_ckp}) minimizes onboard compute energy per useful Mbit for every $f_n \in \mathcal{F}$. When $Y_n(t) > 0$, the SLA penalty $w_Y Y_n(t)(p_{\text{fail}} - \epsilon_{\max})$ may favor shorter intervals to keep $p_{\text{fail}} \le \epsilon_{\max}$. For each $f_n \in \mathcal{F}$, node $n$ evaluates (\ref{eq:sub1_obj}) over a compact set $\mathcal{X}(f_n)$ combining Mode~0, $x_u^*(f_n, \gamma_n)$, and a small log-spaced grid on $[x_{u,\min}, x_{u,\max}]$ with $\tau_{\text{loc}, n} = \min(\tau, Q_n/\mu_{\text{mb}}^{\text{eff}})$. If $\min J_{\text{loc},n} < 0$, node $n$ runs $(f_n^*, x_{u,n}^*)$ for $\tau_{\text{loc},n}^*$; otherwise it sets $\tau_{\text{loc},n}^* = 0$, minimizing (\ref{eq:sub1_obj}) with zero approximation error.

	\subsection{Subproblem 2: Closed-Form ISL Power and Radiation-Aware Dispatch}
	When satellite $n$ considers sending task $D_k$ to neighbor $m \in \mathcal{N}_n$, the weighted ISL communication energy per transmitted Mbit at RF transmit power $P > 0$ is
	\begin{equation}
		\tilde{e}_{\text{ISL}}(P; w_n, w_m) = \frac{w_n\left(\frac{P}{\eta_{\text{PA}}} + P_{\text{RF,tx}}\right) + w_m P_{\text{RF,rx}}}{\frac{B_{\text{ISL}}}{10^6}\log_2(1 + \alpha_{\text{ISL}} P)},
		\label{eq:e_isl_weighted}
	\end{equation}
	where $\alpha_{\text{ISL}} \triangleq g_{\text{ISL}}/N_{\text{noise}}$ is link SNR per Watt, $w_n = V + w_Z Z_n(t)$ and $w_m = V + w_Z Z_m(t)$ are sender and receiver energy weights, and $\eta_{\text{PA}}, P_{\text{RF,tx}}, P_{\text{RF,rx}}, B_{\text{ISL}}$ are the Ka-band radio parameters from Section~II-C. Extending link-level energy-efficient power optimization \cite{isheden2012framework} to asymmetric dual-node Lyapunov weights $(w_n, w_m)$ and remaining slot airtime $\tau_{\text{rem},n,m} \in (0, \tau]$ yields Theorem~2.

	\begin{theorem}[Exact Energy-Efficient ISL Transmit Power]
		Let $c_0 = w_n P_{\text{RF,tx}} + w_m P_{\text{RF,rx}} > 0$ and $c_1 = w_n/\eta_{\text{PA}} > 0$. Then $\tilde{e}_{\text{ISL}}(P; w_n, w_m)$ in (\ref{eq:e_isl_weighted}) is quasiconvex on $P > 0$ and achieves its unique unconstrained minimum at
		\begin{equation}
			P_{\text{EE}}^* = \frac{\exp\!\left(1 + W_0\!\left(\frac{\alpha_{\text{ISL}} c_0 / c_1 - 1}{e}\right)\right) - 1}{\alpha_{\text{ISL}}},
			\label{eq:lambertw_isl}
		\end{equation}
		where $e$ is Euler's number and $W_0(\cdot)$ is the principal Lambert-$W$ branch. Finishing task $D_k$ within remaining airtime $\tau_{\text{rem},n,m} > 0$ requires at least $P_{\min}(D_k, \tau_{\text{rem},n,m}) = (2^{10^6 D_k/(B_{\text{ISL}}\tau_{\text{rem},n,m})} - 1)/\alpha_{\text{ISL}}$. The hop is feasible iff $P_{\min}(D_k, \tau_{\text{rem},n,m}) \le P_{\text{ISL}}^{\max}$, in which case the unique constrained optimum is $P_{n,m,k}^* = \min(\max(P_{\text{EE}}^*, P_{\min}(D_k, \tau_{\text{rem},n,m})),\, P_{\text{ISL}}^{\max})$.
	\end{theorem}
	\begin{proof}
		See Appendix~B.
	\end{proof}

	To exploit spatial radiation gaps at dispatch time while retaining an $O(1/V)$ optimality gap, let $e_{\text{eff}, j}^{\min}(t) = \min_{f \in \mathcal{F}} \min\{e_{\text{eff}}^{\text{M0}}(f, \gamma_j),\, e_{\text{eff}}(f, x_u^*(f, \gamma_j), \gamma_j)\}$ denote node $j$'s minimum onboard compute energy per Mbit at position $\mathbf{p}_j(t)$, and fix a constant weight $\beta_{\text{rad}} > 0$ independent of $V$. For each arriving task $D_k$ at node $n$, the controller compares onboard admission cost $C_{n \to n} = Q_n(t) + \beta_{\text{rad}} e_{\text{eff}, n}^{\min}(t)$ against each feasible neighbor's one-hop offloading cost $C_{n \to m} = Q_m(t) + \tilde{e}_{\text{ISL}}(P_{n,m,k}^*; w_n, w_m) + \beta_{\text{rad}} e_{\text{eff},m}^{\min}(t)$ ($m \in \mathcal{N}_n$, set to $+\infty$ if $P_{\min}(D_k, \tau_{\text{rem},n,m}) > P_{\text{ISL}}^{\max}$), where $\tilde{e}_{\text{ISL}}$ is evaluated at $P_{n,m,k}^*$ from Theorem~2. Node $n$ routes task $k$ to $j^* = \arg\min_{j \in \{n\} \cup \mathcal{N}_n} C_{n \to j}$, updates $Q_{j^*} \leftarrow Q_{j^*} + D_k$, and if $j^* = m \neq n$ deducts $\tau_{\text{tx},k} = D_k/R_{n,m}(P_{n,m,k}^*)$ from $\tau_{\text{rem},n,m}$ so aggregate airtime (\ref{eq:P0_c5}) holds across concurrent arrivals. Sharing $\beta_{\text{rad}}$ across $C_{n \to n}$ and $C_{n \to m}$ cancels equal quiet-sky compute costs while triggering immediate SAA evacuation whenever $\beta_{\text{rad}}(e_{\text{eff},n}^{\min} - e_{\text{eff},m}^{\min}) > \tilde{e}_{\text{ISL}}$.

	\subsection{Online Algorithm, Frame-Drift Stability, and Complexity}
	Algorithm~1 summarizes RA-GLyapunov's per-slot execution. Because intra-plane ISL round-trip propagation ($2 L_{\text{ISL}}/c \approx 18$\,ms) is under $1\%$ of a $2.0$\,s slot, compact beacons $(Q_m, Z_m, \gamma_{0,m})$ can be exchanged across neighbors at each slot boundary with negligible control overhead. Since orbital eclipse and SAA crossings are quasi-periodic over period $T_{\text{orb}}$, we analyze long-term performance via $M$-slot frame drift \cite{neely2010stochastic} with frame length $M = \lceil T_{\text{orb}}/\tau \rceil$.

	\begin{figure}[!t]
		\centering
		\footnotesize
		\begin{tabular}{p{0.94\columnwidth}}
			\toprule
			\textbf{Algorithm 1:} Onboard Perturbed RA-GLyapunov Control (Slot $t$) \\
			\midrule
			\textbf{Input:} Queues $Q_n(t), Z_n(t), Y_n(t)$, neighbor states $(Q_m, Z_m, \gamma_{0,m})$, local radiation $\gamma_0(\mathbf{p}_n(t))$, sunlight $\mathbb{I}_{\text{sun},n}(t)$, arrivals $\{D_k\}$. \\
			1: Set $\tau_{\text{rem},n,m} \leftarrow \tau$ ($\forall m \in \mathcal{N}_n$); get $e_{\text{eff},j}^{\min}(t)$ via (\ref{eq:lambertw_ckp}) and Mode 0. \\
			2: \textbf{for} each arriving task $D_k$ at satellite $n$ \textbf{do} \hfill \emph{// Subproblem 2} \\
			3: \quad Check $P_{\min}(D_k, \tau_{\text{rem},n,m}) \le P_{\text{ISL}}^{\max}$; get $P_{n,m,k}^*$ via (\ref{eq:lambertw_isl}) and compute $C_{n\to n}, C_{n\to m}$ ($+\infty$ if infeasible). \\
			4: \quad Select $j^* = \arg\min_{j \in \{n\} \cup \mathcal{N}_n} C_{n \to j}$. \\
			5: \quad \textbf{if} $j^* = n$ \textbf{then} enqueue $D_k$ in onboard FIFO; $Q_n \leftarrow Q_n + D_k$. \\
			6: \quad \textbf{else} send $D_k$ to $j^*$ at $P_{n,j^*,k}^*$; $\tau_{\text{rem},n,j^*} \leftarrow \tau_{\text{rem},n,j^*} - D_k/R_{n,j^*}$; log $E_{\text{tx}}, E_{\text{rx}}$; $Q_{j^*} \leftarrow Q_{j^*} + D_k$. \\
			7: \textbf{end for} \\
			8: \textbf{if} $Q_n > 0$ \textbf{then} \hfill \emph{// Subproblem 1} \\
			9: \quad For each $f \in \mathcal{F}$, form $\mathcal{X}(f)$ with Mode 0, $x_u^*(f, \gamma_n)$ from (\ref{eq:lambertw_ckp}), and log-grid points; evaluate $J_{\text{loc}, n}$ in (\ref{eq:sub1_obj}). \\
			10:\quad Pick $(f_n^*, x_{u,n}^*) = \arg\min J_{\text{loc}, n}$; set $\tau_{\text{loc},n}^* = \min(\tau, Q_n/\mu_{\text{mb}}^{\text{eff}})$ if $\min J_{\text{loc},n} < 0$, else $\tau_{\text{loc},n}^* = 0$ (capped by battery). \\
			11:\quad Run active compute for $\tau_{\text{loc}, n}^*$; drain onboard FIFO. \\
			12: \textbf{end if} \\
			13: Update $Q_n, Z_n, Y_n$ via (\ref{eq:Q_evol}), (\ref{eq:Z_evol}), (\ref{eq:Y_evol}) and update $B_n$. \\
			\bottomrule
		\end{tabular}
	\end{figure}

	\begin{theorem}[{Frame-Drift Stability, SLA Compliance, and $[O(1/V), O(V)]$ Bound}]
		Suppose arrival rates lie inside the interior of the frame-averaged post-SEU capacity region over orbital frame length $M \ge 1$, so that an orbital-state-dependent policy $\boldsymbol{\alpha}^{\dagger}(t)$ exists with slack $\varepsilon > 0$ achieving frame-averaged optimal energy $\overline{E}^*$ under (\ref{eq:P0_c1})--(\ref{eq:P0_c6}) with battery headroom. Then, for any $V > 0$, fixed $\beta_{\text{rad}} \ge 0$, and shift $\theta_Q = V e_{\text{eff}}^{\text{SAA}}$, RA-GLyapunov ensures that virtual queues $Z_n(t)$ and $Y_n(t)$ are mean-rate stable at rate $O(1/\sqrt{T}) \to 0$ (so (\ref{eq:P0_c2}) and (\ref{eq:P0_c3}) hold with zero violation), and time-average constellation energy and backlog satisfy
		\begin{align}
			\limsup_{T\to\infty}\tfrac{1}{T}\!\sum_{t=0}^{T-1}\!\sum_{n\in\mathcal{N}}\!\mathbb{E}[E_n^{\text{tot}}(t)] &\le \overline{E}^* \!+\! \tfrac{B_M+C_{\text{disp}}}{V}, \label{eq:thm3_energy} \\
			\limsup_{T\to\infty}\tfrac{1}{T}\!\sum_{t=0}^{T-1}\!\sum_{n\in\mathcal{N}}\!\mathbb{E}[Q_n(t)] &\le \tfrac{B_M+C_{\text{disp}}+V\overline{E}^*}{\varepsilon}, \label{eq:thm3_queue}
		\end{align}
		where $\overline{E}^*$ is the optimal long-term energy, $\varepsilon > 0$ is capacity slack, $B_M < \infty$ is a $V$-independent $M$-slot drift constant, and $C_{\text{disp}} \triangleq N\bar{A}\beta_{\text{rad}}(e_{\text{eff}}^{\max} - e_{\text{eff}}^{\text{quiet}}) < \infty$ bounds the radiation-dispatch offset using mean per-node arrival $\bar{A} = \mathbb{E}[A_n(t)]$ and worst-to-quiet energy span $e_{\text{eff}}^{\max} - e_{\text{eff}}^{\text{quiet}}$.
	\end{theorem}
	\begin{proof}
		See Appendix~C.
	\end{proof}

	Per satellite per slot, Step~1 evaluates $|\mathcal{F}|$ closed-form Lambert-$W_0$ roots in $O(|\mathcal{F}|)$ time, Step~2 computes $|\mathcal{N}_n| = 2$ power roots per arrival in $O(1)$ time, and Step~9 scores an $|\mathcal{F}| \times |\mathcal{X}|$ grid in $O(|\mathcal{F}||\mathcal{X}|)$ operations. For $|\mathcal{F}| = 21$ and $|\mathcal{X}| = 30$, a slot requires about $630$ scalar operations and executes in sub-millisecond time on one CPU thread.

	\section{Performance Evaluation}
	We evaluate RA-GLyapunov across paired five-seed one-orbit trials ($T = 2868$ slots of $\tau = 2.0$\,s, $95.6$\,min) and consecutive five-orbit trials ($14\,340$ slots, $7.97$\,h) on a plane of $N = 16$ LEO satellites using identical Poisson task arrival traces across all schemes.

	\begin{figure}[!t]
		\centering
		\subfloat[]{\includegraphics[width=0.49\columnwidth,height=0.34\columnwidth]{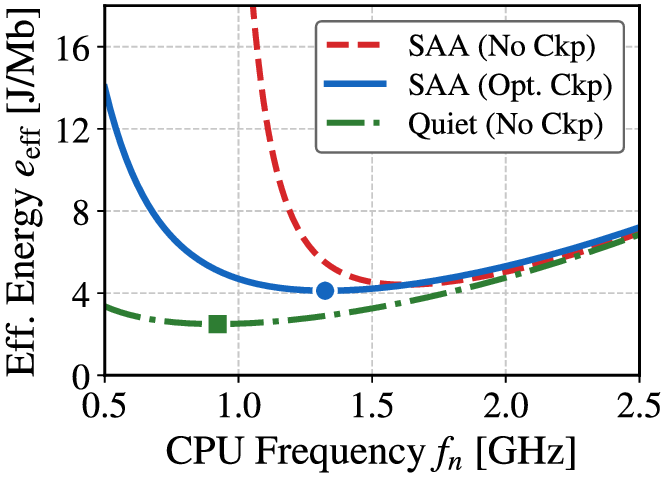}}\hfill%
		\subfloat[]{\includegraphics[width=0.49\columnwidth,height=0.34\columnwidth]{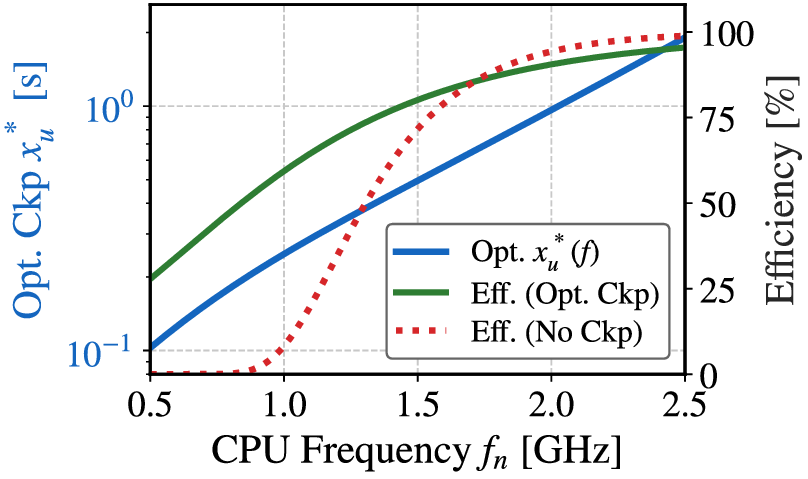}}
		\caption{Single-node physical analysis of the green backfire paradox: (a) effective energy per useful Mbit versus CPU frequency under quiet sky and peak SAA flux (optimal points marked); (b) optimal checkpoint interval $x_u^*(f)$ and compute efficiency $\mu_{\text{mb}}^{\text{eff}}/\mu_{\text{ideal}}$ at peak SAA.}
		\label{fig:paradox}
	\end{figure}

	\subsection{Simulation Parameters and Benchmark Schemes}
	Table~\ref{tab:sim_params} lists all parameters and literature sources for exact reproducibility. Orbit kinematics and Ka-band link budgets follow Starlink Shell~1 and 3GPP TR 38.811 \cite{chaudhry2021laser, 3gpp38811} ($L_{\text{ISL}} = 2700.4$\,km, gain $-125.38$\,dB). Initial RAAN $\Omega_0 = -12^\circ$ places the first ascending arc over the SAA core, while Earth rotation $\omega_E$ shifts ground tracks $24^\circ$ west per orbit across five-orbit trials. Radiation parameters reflect the 550\,km floor, $500\times$ SAA peak, polar horns ($\sigma_{\text{pol}} = 4^\circ$), and DVFS sensitivity $d = 2.5$ \cite{shah2024global, zhu2009reliability}. Each satellite gets $5.0$\,W sunlit compute solar power across $35\%$ eclipse ($3.25$\,W/node sustainable average, $298.3$\,kJ/orbit across 16 nodes) and a $5$\,Wh ($18$\,kJ) battery starting at $60\%$ SoC. Against bounded numerical search (tolerance $10^{-12}$), closed-form roots (\ref{eq:lambertw_ckp}) and (\ref{eq:lambertw_isl}) matched numerical global optima within relative errors $4.24 \times 10^{-8}$ and $1.61 \times 10^{-8}$ ($P_{\text{EE}}^* = 2.415$\,W).

	\begin{table}[!t]
		\centering
		\caption{Simulation Parameters and Literature Sources}
		\label{tab:sim_params}
		\resizebox{\columnwidth}{!}{%
			\begin{tabular}{@{}lll@{}}
				\toprule
				\textbf{Parameter} & \textbf{Value} & \textbf{Source / Basis} \\
				\midrule
				Orbit $H$, inclination $i$, RAAN $\Omega_0$ & $550$\,km, $53^\circ$, $-12^\circ$ & \cite{chaudhry2021laser, 3gpp38811} \\
				Satellites $N$, ISL distance $L_{\text{ISL}}$ & $16$, $2700.4$\,km & Intra-plane ring \\
				Slot $\tau$, 1-orbit / 5-orbit horizon $T$ & $2.0$\,s, $2868$ / $14\,340$ slots & $95.6$\,min / $7.97$\,h \\
				Quiet SEU $\gamma_0^{\text{quiet}}$, $M_{\text{SAA}}$, $M_{\text{pol}}$ & $5\times 10^{-5}\,\text{s}^{-1}$, $500\times$, $40\times$ & \cite{shah2024global, zhu2009reliability} \\
				SAA $(\phi_{\text{SAA}}, \psi_{\text{SAA}})$, $(\sigma_\phi, \sigma_\psi)$, $\sigma_{\text{pol}}$ & $(-30^\circ, -45^\circ)$, $(12^\circ, 22^\circ)$, $4^\circ$ & \cite{shah2024global} \\
				DVFS fault sensitivity $d$ & $2.5$ (range $[2, 4]$) & \cite{zhu2009reliability} \\
				COTS CPU range $\mathcal{F}$ ($21$ steps) & $[0.5, 2.5]$\,GHz & \cite{denby2020orbital, tang2021computation} \\
				Switched cap. $\kappa$, static $P_{\text{stat}}$ & $10^{-27}\,\text{W}\cdot\text{s}^3$, $1.5$\,W & \cite{tang2021computation, mao2016dynamic} \\
				Ckp $\delta_c$, $\delta_r$, $E_{\text{ckp}}$, $[x_{u,\min}, x_{u,\max}]$ & $0.04$\,s, $0.05$\,s, $0.12$\,J, $[0.1, 20]$\,s & \cite{gelenbe1979optimum, nicola1990comparative} \\
				Task rate $\lambda_{\text{task}}$, size $D_k$, density $\rho_c$ & $0.85$/slot, $U[1,3]$\,Mb, $1000$\,cyc/b & \cite{tang2021computation, zhang2024dynamic} \\
				Deadline $T_{\max}$, seg. SLA $\epsilon_{\max}$ & $10.0$\,s, $5\%$ & Real-time QoS \\
				Ka-band $f_c$, $B_{\text{ISL}}$, $G_{\text{tx}}=G_{\text{rx}}$ & $26$\,GHz, $20$\,MHz, $32$\,dBi & \cite{3gpp38811} \\
				Noise temp. $T_{\text{sys}}$, $P_{\text{ISL}}^{\max}$, $\eta_{\text{PA}}$ & $500$\,K, $8$\,W, $0.35$ & \cite{3gpp38811} \\
				Active ISL RF circuit $P_{\text{RF,tx}}, P_{\text{RF,rx}}$ & $4.0$\,W, $4.0$\,W & Ka-band RF chain \\
				Solar $P_{\text{solar}}$, eclipse $\beta_{\text{ecl}}$, battery $B_{\max}$ & $5.0$\,W, $35\%$, $18$\,kJ ($5$\,Wh) & \cite{denby2020orbital, li2024battery} \\
				Lyapunov $V$, $\beta_{\text{rad}}$, $w_Z$, $w_Y$ & $3.5, 3.5\,\text{Mb}^2/\text{J}$, $0.01$, $25.0$ & \cite{neely2010stochastic} \\
				\bottomrule
		\end{tabular}}
	\end{table}

	We compare RA-GLyapunov against four baselines on the same SEU renewal, aggregate-airtime ISL, and battery-guard simulator. \emph{RB-Lyapunov (Radiation-Blind)} runs identical perturbed Lyapunov and Lambert-$W_0$ ISL control under an error-free chip assumption ($\hat{\gamma} = 0$, Mode~0), modeling prior Lyapunov SEC schemes \cite{mao2016dynamic, tang2024stochastic}. \emph{RA-Local (No ISL)} retains radiation-aware DVFS, Mode~0/1 Lambert-$W_0$ checkpointing, and virtual queues with ISL disabled to isolate peer offloading. \emph{Conservative-MaxFreq} forces $f_{\max} = 2.5$\,GHz when $\gamma_0 \ge 20\gamma_0^{\text{quiet}}$ and $1.6$\,GHz outside with $x_u = 0.5$\,s and queue-gap offloading ($Q_n - Q_m > 3.0$\,Mb at $4.0$\,W). \emph{Static-Greedy} fixes $f = 1.2$\,GHz, $x_u = 1.0$\,s, and greedy neighbor offloading ($Q_n - Q_m > 1.5$\,Mb at $3.0$\,W).

	\begin{figure}[!t]
		\centering
		\subfloat[]{\includegraphics[width=0.49\columnwidth,height=0.33\columnwidth]{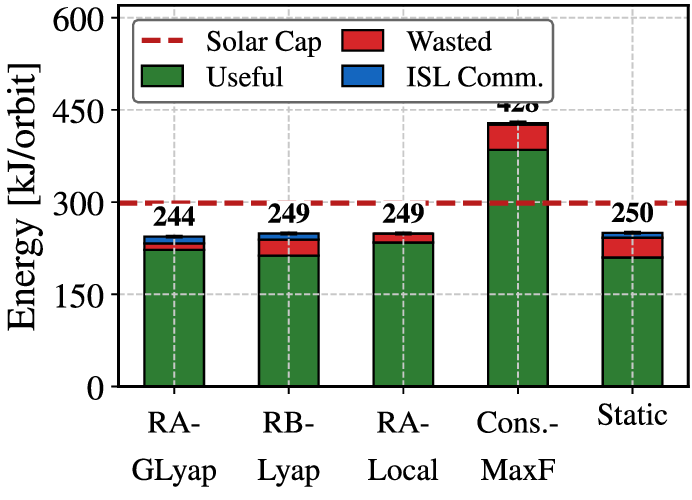}}\hfill%
		\subfloat[]{\includegraphics[width=0.49\columnwidth,height=0.33\columnwidth]{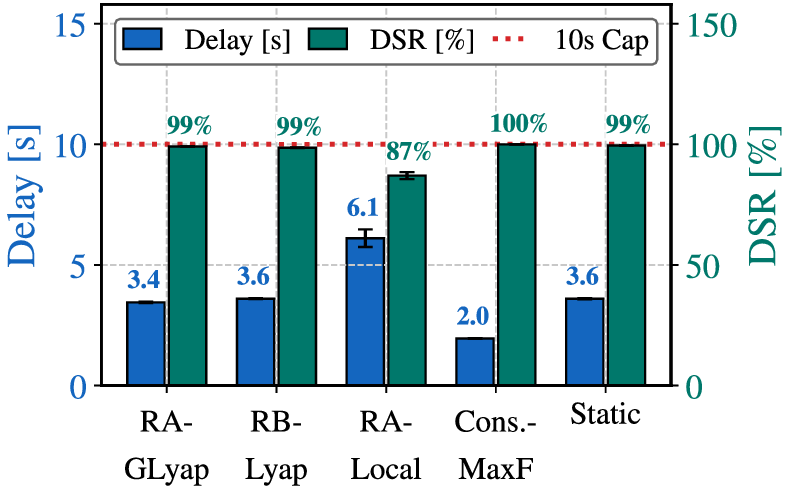}}\\
		\subfloat[]{\includegraphics[width=0.49\columnwidth,height=0.33\columnwidth]{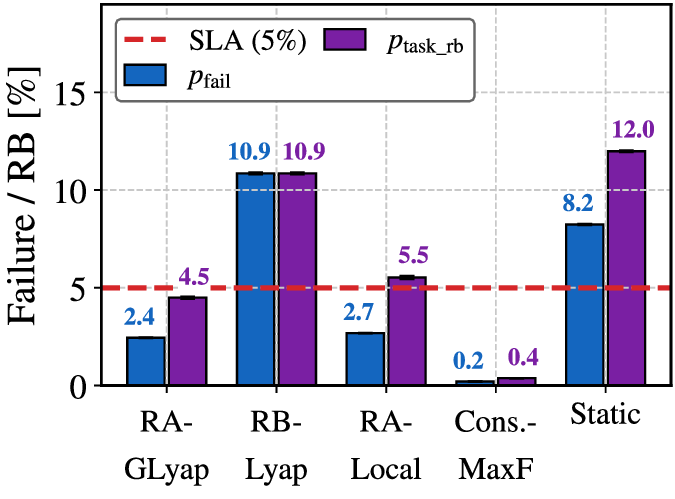}}\hfill%
		\subfloat[]{\includegraphics[width=0.49\columnwidth,height=0.33\columnwidth]{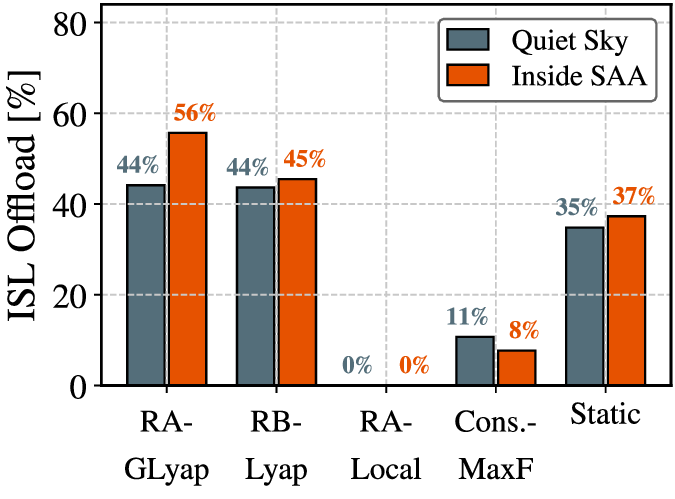}}
		\caption{Constellation-wide paired five-seed benchmark across one orbit ($N=16$, 95\% CIs): (a) stacked energy versus solar ceiling; (b) average delay and 10\,s deadline satisfaction; (c) per-segment SLA ($p_{\text{fail}} \le 5\%$) and task rollback probability ($p_{\text{task\_rb}}$); (d) ISL offloading ratio outside versus inside the SAA.}
		\label{fig:scorecard}
	\end{figure}

	\subsection{Single-Node Physics: The Green Backfire Paradox}
	To motivate our coupled controller, we first inspect one isolated satellite across the DVFS span. Fig.~\ref{fig:paradox}(a) compares effective energy per useful Mbit across quiet sky and peak SAA under Mode~0 (no checkpointing) and Mode~1 (Theorem~1), while Fig.~\ref{fig:paradox}(b) plots optimal checkpoint interval $x_u^*(f)$ and compute efficiency $\mu_{\text{mb}}^{\text{eff}}/\mu_{\text{ideal}}$ at peak SAA. In quiet sky (green dash-dot curve), soft errors are rare and energy follows the usual balance of cubic dynamic power and leakage with a broad minimum near $0.92$\,GHz ($2.49$\,J/Mbit). At peak SAA, this reverses: without checkpointing (red dashed), slowing clocks drives repeated restarts and shoots energy upward as useful efficiency (red dotted in Fig.~\ref{fig:paradox}(b)) collapses below $1.0$\,GHz. Theorem~1 (blue) tightens $x_u^*(f)$ as frequency drops, preserving compute efficiency (green solid) and restoring a shifted U-shaped minimum near $1.32$\,GHz ($4.12$\,J/Mbit). Because even this SAA optimum costs much more per Mbit than clean sky, one-hop ISL offloading to a clean neighbor yields a net energy saving.

	\subsection{Constellation-Wide Benchmark and SAA-Zone Behavior}
	Since peer offloading adds receiver compute and Ka-band transceiver burn, Fig.~\ref{fig:scorecard}(a)--(d) and Table~\ref{tab:results} evaluate paired five-seed constellation averages ($\pm$ 95\% CIs) across all five schemes, while Table~\ref{tab:saa_zone} isolates high-radiation SAA-transit behavior ($\gamma_0 \ge 20\gamma_0^{\text{quiet}}$ on Satellite~0).

	\begin{table*}[!t]
		\centering
		\caption{Paired Five-Seed One-Orbit Benchmark (Mean $\pm$ 95\% CI, $N=16$, Solar Ceiling $= 298.3$\,kJ) and Five-Orbit Survival}
		\label{tab:results}
		\resizebox{\textwidth}{!}{%
			\begin{tabular}{@{}lccccccccccc@{}}
				\toprule
				\textbf{Scheme} & \textbf{Tot. Energy} & \textbf{Waste} & \textbf{Avg. Delay} & \textbf{DSR} & \textbf{Seg. SLA} & \textbf{Task RB} & \textbf{SEUs/Mb} & \textbf{Offload (Q/SAA)} & \textbf{5-Orb. Min SoC} & \textbf{Outages} & \textbf{Slot} \\
				 & [kJ/orbit] & [\%] & [s] & ($10$\,s) & ($p_{\text{fail}}\!\le\!5\%$) & $p_{\text{task\_rb}}$ [\%] & $\nu_{\text{SEU}}$ & [\%] & (Worst Sat) [\%] & (5-Orb.) & [ms] \\
				\midrule
				\textbf{RA-GLyapunov (OURS)} & \textbf{243.9$\pm$1.3} & \textbf{4.33} & 3.44$\pm$0.03 & 99.1\% & \textbf{2.44\% (Pass)} & \textbf{4.50} & \textbf{0.0249} & 44.1 / \textbf{55.7} & 31.6\% & \textbf{0} & 0.22 \\
				RB-Lyapunov (Rad-Blind) & 248.9$\pm$1.3 & 10.46 & 3.60$\pm$0.02 & 98.6\% & 10.86\% (Fail) & 10.86 & 0.1617 & 43.6 / 45.5 & 33.7\% & 0 & 0.08 \\
				RA-Local (No ISL) & 248.8$\pm$1.3 & 5.82 & 6.11$\pm$0.36 & 87.0\% & 2.68\% (Pass) & 5.53 & 0.0312 & 0.0 / 0.0 & 34.4\% & 0 & 0.17 \\
				Conservative-MaxFreq & 428.4$\pm$2.4 & 9.64 & 1.95$\pm$0.01 & 100.0\% & 0.21\% (Pass) & 0.38 & 0.0019 & 10.7 / 7.7 & \textbf{0.0\% (Fail)} & \textbf{168\,929} & 0.02 \\
				Static-Greedy & 250.1$\pm$1.4 & 12.82 & 3.60$\pm$0.03 & 99.5\% & 8.24\% (Fail) & 11.99 & 0.1259 & 34.8 / 37.3 & 32.0\% & 0 & 0.03 \\
				\bottomrule
		\end{tabular}}
	\end{table*}

	\begin{figure*}[!t]
		\centering
		\subfloat[]{\includegraphics[width=0.325\textwidth,height=0.22\textwidth]{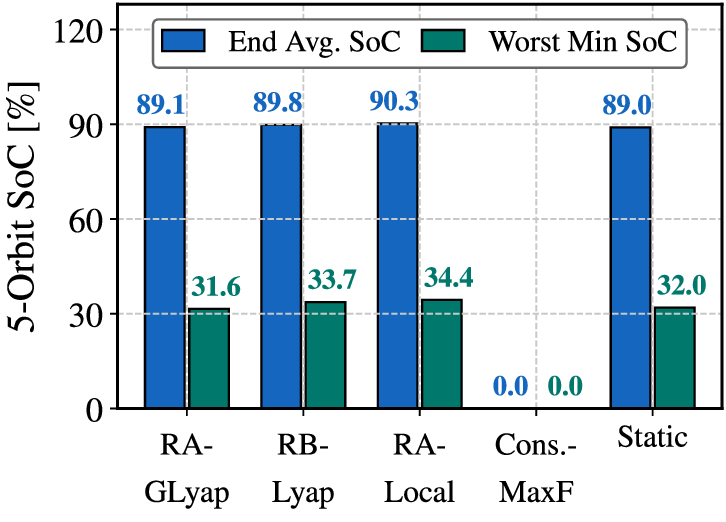}}\hfill%
		\subfloat[]{\includegraphics[width=0.325\textwidth,height=0.22\textwidth]{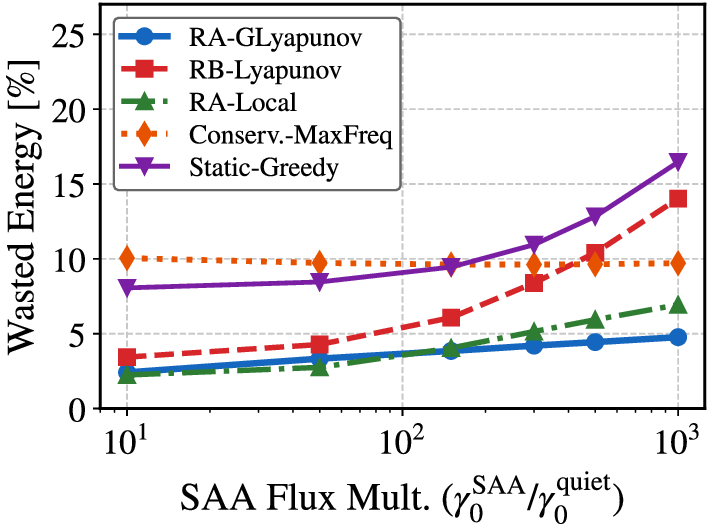}}\hfill%
		\subfloat[]{\includegraphics[width=0.325\textwidth,height=0.22\textwidth]{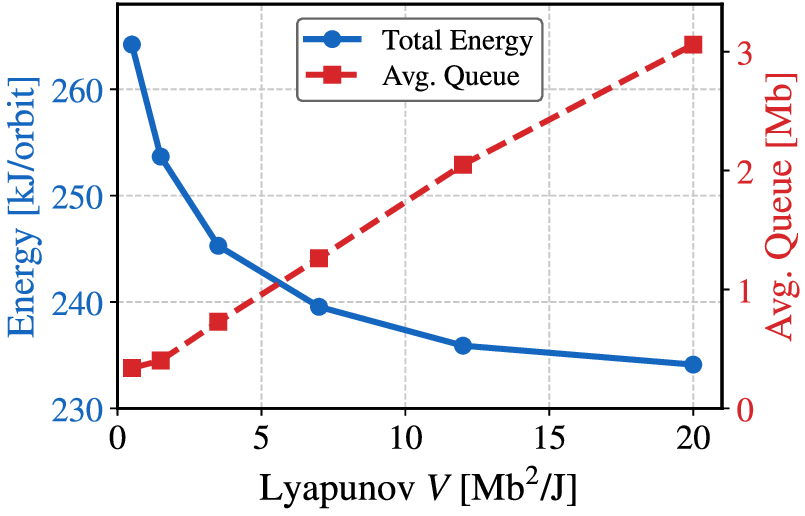}}
		\caption{Multi-orbit survival and sensitivity across the five schemes: (a) five-orbit ($7.97$\,h) final average and worst-satellite minimum SoC ($N=16$); (b) wasted energy share as SAA peak flux scales from $10\times$ to $1000\times$; (c) Theorem~3's $[O(1/V), O(V)]$ trade-off for RA-GLyapunov across $V \in [0.5, 20]$.}
		\label{fig:battery_sev}
	\end{figure*}

	In Fig.~\ref{fig:scorecard}(a) and Table~\ref{tab:results}, RA-GLyapunov attains the lowest total constellation energy and wasted-energy share. Total energy savings over RB-Lyapunov and RA-Local are modest (about $2\%$, outside the tight paired CIs), whereas wasted recomputation energy falls by over half against RB-Lyapunov and by two-thirds against Static-Greedy. Conservative-MaxFreq exceeds the dashed solar ceiling by a wide margin due to cubic high-clock dynamic power.

	Comparing RA-GLyapunov with RA-Local in Fig.~\ref{fig:scorecard}(b) isolates one-hop ISL queueing gains: both know orbital radiation and pass the SLA, yet disabling peer links traps SAA nodes behind local slowdown. Radiation-aware offloading cuts average delay by over two-fifths and raises 10\,s deadline satisfaction by over twelve percentage points at lower total energy, while also beating RB-Lyapunov and Static-Greedy in delay with zero aggregate ISL airtime blocks across all seeds.

	Fig.~\ref{fig:scorecard}(c) and Table~\ref{tab:results} report both the segment SLA ($p_{\text{fail}} \le 5\%$) and segment-independent task rollback $p_{\text{task\_rb}}$ and SEUs per Mbit $\nu_{\text{SEU}}$. RB-Lyapunov and Static-Greedy fail the SLA and suffer over fivefold higher SEUs per Mbit than RA-GLyapunov. RA-GLyapunov passes the SLA with wide margin and lowers both $p_{\text{task\_rb}}$ and $\nu_{\text{SEU}}$ relative to RA-Local by evacuating tasks out of high-flux arcs. Fig.~\ref{fig:scorecard}(d) confirms this mechanism: RA-GLyapunov lifts offloading by over eleven percentage points inside the SAA, whereas RB-Lyapunov stays almost flat across quiet and SAA regions, showing that radiation foresight drives evacuation. Table~\ref{tab:saa_zone} confirms this inside the SAA itself: RA-Local builds severe congestion (mean $5.72$\,Mb, peak $27.16$\,Mb) and RB-Lyapunov wastes $20.8\%$ of SAA energy on rollbacks, whereas RA-GLyapunov offloads $56.4\%$, holds mean queue to $0.65$\,Mb, and cuts SAA waste to under half of RB-Lyapunov.

	\begin{table}[!t]
		\centering
		\caption{High-Radiation SAA-Zone Behavior Across All Five Schemes ($\gamma_0 \ge 20\gamma_0^{\text{quiet}}$, Satellite 0 Transit)}
		\label{tab:saa_zone}
		\resizebox{\columnwidth}{!}{%
			\begin{tabular}{@{}lcccc@{}}
				\toprule
				\textbf{Scheme} & \textbf{Mean Queue} & \textbf{Peak Queue} & \textbf{SAA Waste} & \textbf{SAA Offload} \\
				 & [Mbits] & [Mbits] & [\%] & [\%] \\
				\midrule
				\textbf{RA-GLyapunov} & \textbf{0.65} & 6.03 & \textbf{9.4} & \textbf{56.4} \\
				RB-Lyapunov & 0.94 & 5.62 & 20.8 & 40.6 \\
				RA-Local & 5.72 & 27.16 & 11.2 & 0.0 \\
				Conservative-MaxFreq & 0.03 & 2.97 & 8.7 & 8.9 \\
				Static-Greedy & 1.09 & 8.27 & 18.5 & 33.5 \\
				\bottomrule
		\end{tabular}}
	\end{table}

	\subsection{Multi-Orbit Battery Survival and Sensitivity Analysis}
	Three questions remain after single-orbit runs: multi-orbit battery survival across eclipses, storm-level radiation scaling, and Theorem~3's $[O(1/V), O(V)]$ law (Fig.~\ref{fig:battery_sev}(a)--(c)).

	Fig.~\ref{fig:battery_sev}(a) compares final constellation-average and worst-satellite minimum battery SoC across five orbits ($7.97$\,h, $120^\circ$ Earth rotation). Conservative-MaxFreq drains to $0\%$ early in Orbit~2 with sustained blackouts ($168\,929$ outage slots in Table~\ref{tab:results}). All four sustainable controllers finish near $89\%$--$90\%$ average SoC; among them, RA-GLyapunov holds a $31.6\%$ worst-satellite minimum SoC with zero outages while meeting reliability and deadline targets. In Fig.~\ref{fig:battery_sev}(b), as SAA peak flux scales from $10\times$ to $1000\times$, rollback waste under Static-Greedy and RB-Lyapunov climbs steep slopes and RA-Local degrades with no ISL escape, whereas RA-GLyapunov keeps the lowest, flattest curve throughout. In Fig.~\ref{fig:battery_sev}(c), sweeping $V$ fortyfold under Algorithm~1 yields a smooth $O(1/V)$ drop in total energy alongside straight $O(V)$ backlog growth, confirming Theorem~3's $V$-independent frame-drift bound.

	\section{Conclusion}
	This paper studied radiation-aware offloading and DVFS control for LEO edge constellations on COTS chips. Coupling orbital radiation maps, exponential DVFS--SEU sensitivity, and renewal checkpointing exposed the green backfire paradox, where naive low-voltage scaling inflates rollback waste and delay. Our RA-GLyapunov controller resolves this via perturbed Lyapunov control, closed-form Lambert-$W_0$ solutions for onboard checkpointing and dual-node weighted Ka-band ISL power under slot airtime limits, and an $M$-slot frame-drift proof of $O(1/\sqrt{T})$ mean-rate stability, zero SLA violation, and $[O(1/V), O(V)]$ optimality. Paired five-seed and five-orbit tests on a 16-satellite plane verified the lowest total and wasted energy, gains in delay, deadlines, and segment- and task-level reliability, and zero-outage battery reserves at sub-millisecond slot complexity. Future work will incorporate cross-plane optical ISLs, ground-gateway rain fading, and thermal limits.

	\appendices

	\section{Proof of Theorem 1}
	\renewcommand{\theequation}{A.\arabic{equation}}
	\renewcommand{\theHequation}{A.\arabic{equation}}
	\setcounter{equation}{0}
	Drop node subscripts and set $A = P_{\text{base}}(f)(\frac{1}{\gamma} + \delta_r) > 0$, $B = E_{\text{ckp}} \ge 0$. From (\ref{eq:e_eff_expanded}), minimizing $e_{\text{eff}}(f, x_u, \gamma)$ over $x_u > 0$ equals minimizing $h(x_u) \triangleq [A(e^{\gamma(x_u + \delta_c)} - 1) + B]/x_u$ for $x_u > 0$, where $x_u$ is useful segment length, $\gamma$ is the SEU rate, and $\delta_c$ is commit time. Differentiating $h(x_u)$ gives $h'(x_u) = N(x_u)/x_u^2$, with numerator $N(x_u) = A e^{\gamma(x_u + \delta_c)}(\gamma x_u - 1) + A - B$ and derivative $N'(x_u) = A \gamma^2 x_u e^{\gamma(x_u + \delta_c)} > 0$ for all $x_u > 0$. Since $N(x_u)$ rises from $N(0^+) = A(1 - e^{\gamma\delta_c}) - B < 0$ to $+\infty$, $N(x_u) = 0$ has a unique root $x_u^* > 0$, proving unimodality. Setting $N(x_u^*) = 0$ and multiplying by $e^{-(1 + \gamma\delta_c)}/A$ yields $(\gamma x_u^* - 1)\,e^{\gamma x_u^* - 1} = (\frac{B}{A} - 1)e^{-(1 + \gamma\delta_c)} \triangleq z$, where $z \ge -e^{-(1 + \gamma\delta_c)} > -e^{-1}$ since $B \ge 0, A > 0, \gamma\delta_c > 0$. On $z > -e^{-1}$, $w e^w = z$ has unique real root $w = W_0(z) > -1$ \cite{corless1996lambert}. Solving $\gamma x_u^* - 1 = W_0(z)$ gives (\ref{eq:lambertw_ckp}) with $x_u^* > 0$, and unimodality implies clipping to $[x_{u,\min}, x_{u,\max}]$ gives the global optimum. \hfill $\blacksquare$

	\section{Proof of Theorem 2}
	\renewcommand{\theequation}{B.\arabic{equation}}
	\renewcommand{\theHequation}{B.\arabic{equation}}
	\setcounter{equation}{0}
	Set $\alpha = \alpha_{\text{ISL}} > 0$, $c_0 = w_n P_{\text{RF,tx}} + w_m P_{\text{RF,rx}} > 0$, and $c_1 = w_n/\eta_{\text{PA}} > 0$. Dropping positive factor $\frac{10^6 \ln 2}{B_{\text{ISL}}}$, minimizing (\ref{eq:e_isl_weighted}) on $P > 0$ matches minimizing $g(P) = (c_0 + c_1 P)/\ln(1 + \alpha P)$. Under the monotone change $u = 1 + \alpha P \in (1, \infty)$, $g(P) = \frac{c_1}{\alpha}\tilde{g}(u)$ where $\tilde{g}(u) = (u + \beta)/\ln u$ and $\beta \triangleq \alpha c_0/c_1 - 1 > -1$. Its derivative is $\tilde{g}'(u) = (u \ln u - u - \beta)/(u(\ln u)^2) \triangleq M(u)/(u(\ln u)^2)$, where $M(u) = u\ln u - u - \beta$ determines the sign of $\tilde{g}'(u)$. Since $M'(u) = \ln u > 0$ for $u > 1$, $M(1^+) = -\alpha c_0/c_1 < 0$, and $M(\infty) = +\infty$, $M(u) = 0$ has a unique root $u^* > 1$, proving quasiconvexity. From $u^*(\ln u^* - 1) = \beta$, dividing by $e$ and defining the shifted log-SNR variable $v = \ln u^* - 1$ gives $v e^v = \beta/e > -1/e$. Thus $v = W_0(\beta/e)$, $u^* = \exp(1 + W_0(\beta/e))$, and $P_{\text{EE}}^* = (u^* - 1)/\alpha$, yielding (\ref{eq:lambertw_isl}). Finishing $D_k$ within $\tau_{\text{rem},n,m}$ requires $R_{n,m}(P) \ge D_k/\tau_{\text{rem},n,m}$, i.e., $P \ge P_{\min}(D_k, \tau_{\text{rem},n,m})$. The feasible interval $[P_{\min}, P_{\text{ISL}}^{\max}]$ is nonempty iff $P_{\min} \le P_{\text{ISL}}^{\max}$, on which quasiconvexity gives the unique optimum $P_{n,m,k}^* = \min(\max(P_{\text{EE}}^*, P_{\min}), P_{\text{ISL}}^{\max})$. \hfill $\blacksquare$

	\section{Proof of Theorem 3}
	\renewcommand{\theequation}{C.\arabic{equation}}
	\renewcommand{\theHequation}{C.\arabic{equation}}
	\setcounter{equation}{0}
	Let $\tilde{Q}_n = Q_n + \theta_Q$, $A_n^{\text{in}} = a_{n,n} + \sum_{m \in \mathcal{N}_n} a_{m,n}$, $\bar{E}_{\text{s}} \triangleq \bar{E}_{\text{solar}}$, and $X^+ \triangleq X(t+1)$ with index $t$ omitted. Because $s_n \le Q_n + A_n^{\text{in}}$ in (\ref{eq:Q_evol}), $\tilde{Q}_n^+ = \tilde{Q}_n + A_n^{\text{in}} - s_n$ holds with zero boundary clipping. Squaring this exact identity removes any $\theta_Q$-dependent error, and applying $(\max[0, u])^2 \le u^2$ to (\ref{eq:Z_evol})--(\ref{eq:Y_evol}) gives
	\begin{align}
		\tfrac{1}{2}\big((\tilde{Q}_n^+)^2\!-\!\tilde{Q}_n^2\big) &\le \tfrac{1}{2}\big((A_n^{\text{in}})^2\!+\!s_n^2\big) + \tilde{Q}_n(A_n^{\text{in}}\!-\!s_n), \label{eq:appC_Q} \\
		\tfrac{1}{2}\big((Z_n^+)^2\!-\!Z_n^2\big) &\le \tfrac{1}{2}\big(E_{\max}^2\!+\!\bar{E}_{\text{s}}^2\big) + Z_n(E_n^{\text{tot}}\!-\!\bar{E}_{\text{s}}), \label{eq:appC_Z} \\
		\tfrac{1}{2}\big((Y_n^+)^2\!-\!Y_n^2\big) &\le \tfrac{1}{2}s_{\max}^2 + Y_n s_n(p_{\text{fail},n}\!-\!\epsilon_{\max}), \label{eq:appC_Y}
	\end{align}
	where $s_{\max} = \tau f_{\max}/(\rho_c 10^6)$ bounds per-slot service and $E_{\max} = \tau(P_{\text{base}}(f_{\max}) + E_{\text{ckp}}/\delta_c + 2 P_{\text{ISL}}^{\max}/\eta_{\text{PA}} + 4 P_{\text{RF}})$ bounds per-slot energy. Weighting (\ref{eq:appC_Q})--(\ref{eq:appC_Y}) by $1, w_Z, w_Y$, summing over $n \in \mathcal{N}$, taking conditional expectations, and adding $V\sum_n \mathbb{E}[E_n^{\text{tot}}(t)\mid\boldsymbol{\Theta}(t)]$ yields (\ref{eq:dpp_bound}) with $B_0 = \frac{1}{2}\sum_n [\mathbb{E}[(A_n^{\text{in}})^2] + (1+w_Y)s_{\max}^2 + w_Z(E_{\max}^2 + \bar{E}_{\text{s}}^2)]$, which is independent of $V$ and $\theta_Q$.

	In Algorithm~1, Step~10 minimizes (\ref{eq:sub1_obj}) with zero error. In Step~4, comparing $C_{n\to n}$ and $C_{n\to m}$ to exact DPP cost $Q_j + \mathbb{I}_{j\neq n}\tilde{e}_{\text{ISL}}$ adds at most $\beta_{\text{rad}}(e_{\text{eff}}^{\max} - e_{\text{eff}}^{\text{quiet}})$ per bit; summing across $\mathcal{N}$ gives an offset bounded by $C_{\text{disp}} = N\bar{A}\beta_{\text{rad}}(e_{\text{eff}}^{\max} - e_{\text{eff}}^{\text{quiet}}) < \infty$, independent of $V$ and queues.

	For quasi-periodic orbital cycles of frame length $M \ge 1$, define $\Delta_M(\boldsymbol{\Theta}(t_0)) = \mathbb{E}[L(\boldsymbol{\Theta}(t_0+M)) - L(\boldsymbol{\Theta}(t_0)) \mid \boldsymbol{\Theta}(t_0)]$. Summing the 1-slot DPP bound over $t \in \{t_0, \dots, t_0+M-1\}$ and shifting weights back to $\boldsymbol{\Theta}(t_0)$ via bounded per-slot changes ($|\tilde{Q}_n(t)-\tilde{Q}_n(t_0)| \le (t-t_0)\Delta Q_{\max}$, analogous bounds for $Z_n, Y_n$) introduces a $V$-independent frame constant $B_M = B_0 + \frac{M-1}{2}D_{\max}$ \cite{neely2010stochastic}, where $D_{\max}$ bounds single-slot cross-product drift. Substituting policy $\boldsymbol{\alpha}^{\dagger}(t)$ with $\frac{1}{M}\sum_t\mathbb{E}[A_n^{\text{in}}-s_n] \le -\varepsilon$, $\frac{1}{M}\sum_t\mathbb{E}[E_n^{\text{tot}}-\bar{E}_{\text{s}}] \le 0$, $\frac{1}{M}\sum_t\mathbb{E}[s_n(p_{\text{fail},n}-\epsilon_{\max})] \le 0$, and energy $\overline{E}^*$ gives
	\begin{align}
		&\Delta_M(\boldsymbol{\Theta}(t_0)) + V \!\sum_{t=t_0}^{t_0+M-1}\!\sum_{n \in \mathcal{N}}\!\mathbb{E}\big[E_n^{\text{tot}}(t)\mid\boldsymbol{\Theta}(t_0)\big] \nonumber \\
		&\quad \le M(B_M\!+\!C_{\text{disp}}\!+\!V\overline{E}^*) - M\varepsilon \!\sum_{n \in \mathcal{N}}\! \tilde{Q}_n(t_0),
		\label{eq:appC_drift}
	\end{align}
	where $t_0$ is the frame start and $\varepsilon > 0$ is capacity slack. Summing (\ref{eq:appC_drift}) over $R$ frames ($T = RM$), taking expectations, and telescoping $L(\boldsymbol{\Theta}(T)) - L(\boldsymbol{\Theta}(0))$ gives (\ref{eq:thm3_energy}) after dividing by $TV$ ($L \ge 0, \tilde{Q}_n \ge Q_n \ge 0$) and (\ref{eq:thm3_queue}) after dividing by $T\varepsilon$ ($E_n^{\text{tot}} \ge 0$), with $V$-independent $B_M, C_{\text{disp}}$. In addition, (\ref{eq:appC_drift}) implies $\mathbb{E}[L(\boldsymbol{\Theta}(T))] \le L(\boldsymbol{\Theta}(0)) + T(B_M + C_{\text{disp}} + V\overline{E}^*) = O(T)$, so $\mathbb{E}[L(\boldsymbol{\Theta}(T))]/T^2 = O(1/T) \to 0$. By Jensen's inequality, $\frac{w_Z}{2}(\mathbb{E}[Z_n(T)])^2 \le \mathbb{E}[L(\boldsymbol{\Theta}(T))]$, giving $\mathbb{E}[Z_n(T)]/T \le \sqrt{2\mathbb{E}[L(\boldsymbol{\Theta}(T))]/(w_Z T^2)} = O(1/\sqrt{T}) \to 0$, and the same gives $\mathbb{E}[Y_n(T)]/T = O(1/\sqrt{T}) \to 0$. Thus $Z_n, Y_n$ are mean-rate stable and (\ref{eq:P0_c2})--(\ref{eq:P0_c3}) hold \cite{neely2010stochastic}. \hfill $\blacksquare$

	\bibliographystyle{IEEEtran}
	\bibliography{references}

\end{document}